\documentclass[conference]{IEEEtran}
\usepackage[T1]{fontenc}
\usepackage[utf8]{inputenc}
\usepackage{cite}
\usepackage{amsmath,amssymb}
\usepackage{graphicx}
\usepackage{booktabs}
\usepackage{array}
\usepackage{siunitx}
\usepackage{microtype}
\usepackage{url}
\usepackage[hidelinks]{hyperref}
\newcommand{\J}{\mathbf{J}}
\newcommand{\Sig}{\boldsymbol{\Sigma}}
\newcommand{\T}{^{\mathsf{T}}}
\newcommand{\smin}{\sigma_{\min}}
\newcommand{\CVI}{\mathrm{CVI}}
\DeclareSIUnit[quantity-product={}]\percent{\%}
\DeclareSIUnit\pu{pu}
\DeclareSIUnit\MVA{MVA}
\DeclareSIUnit\Mvar{Mvar}

\begin{document}
\title{PMU-Based Jacobian Estimation and\\
Covariance Volatility Indicators for\\
Dynamic Security Assessment with\\
Grid-Following and Grid-Forming Inverters}

\IEEEoverridecommandlockouts % lets \thanks work in conference mode
\author{\IEEEauthorblockN{Douglas A. Bowman\thanks{D. A. Bowman, deceased, was with the Southwest Power Pool, Little Rock, AR, USA.}}
\IEEEauthorblockA{\textit{Southwest Power Pool}\\
Little Rock, AR, USA}
\and
\IEEEauthorblockN{Roy A. McCann}
\IEEEauthorblockA{\textit{Department of Electrical Engineering and Computer Science}\\
\textit{University of Arkansas}, Fayetteville, AR, USA}}
\maketitle

\begin{abstract}
Rising inverter-based generation increases the need for indicators that show, from measurements alone, how close a power system is to instability. This paper estimates the power flow Jacobian from phasor measurement unit (PMU) data and pairs it with a covariance volatility indicator (CVI) for dynamic security assessment. The Jacobian is shown to be the map between the covariances of power injections and of bus voltages and angles. It is recovered from time-lagged covariances, which PMU noise does not bias. The CVI is the largest growth in voltage and angle covariance relative to a secure baseline, corrected for changes in load randomness. Both are tested on synthetic PMU data from a nonlinear four-bus model with a synchronous generator and either a grid-following or a grid-forming inverter, with MATPOWER as the reference. With 0.05\% phasor error and 60~s windows, the median Jacobian error is 5\%, against 50\% for total least squares. With grid-following control, stability is lost near the static limit, and the smallest singular value of the Jacobian falls to 12\% of its base value. With grid-forming control, an oscillatory limit appears at much lower loading, where that singular value is still 78\% of base; the CVI has risen eightfold just before it. The two indicators are shown to be complementary.
\end{abstract}

\section{Introduction}
Global photovoltaic (PV) additions grew from about \SI{40}{GW} in 2014 to more than \SI{400}{GW} in 2023, bringing installed capacity to \SI{1.6}{TW}, and analysts expect 4 to \SI{15}{TW} by 2050~\cite{nrel2024}. Deep learning on aerial images is used to profile this fleet~\cite{tran2025}. The operational effect of so many inverter-based resources (IBRs) has prompted orders, standards, and guidelines from FERC, NERC, and the IEEE~\cite{ferc2023,ferc901,nerc_strategy,ieee2800}, and a series of disturbance events in North America has added urgency~\cite{nerc_events}. Planners are responding with hybrid AC/DC expansion~\cite{ahanch2024,ahanch2026}, controllable compensation~\cite{ahanch2023}, and plans for large data center loads~\cite{ahanch2025}. Operators are also asked to run existing lines closer to their limits~\cite{canas2026} and to weigh a wider set of risks~\cite{mahmood2025}. Each trend raises the value of an indicator that shows, from measurements alone, how far the system is from instability.

\subsection{Metrics for Synchronous Resources}
Power system stability is classified in~\cite{kundur2004}. \emph{Critical clearing time}, the longest fault duration from which synchronism is retained, is the traditional transient measure, and it can be read in terms of quantities such as prefault power transfer~\cite{sauer2018}. The \emph{transient stability margin index} compares it with the expected clearing time~\cite{robinson1978}. Synchrophasors allow related quantities to be tracked online: angle instability has been detected from measured center-of-inertia angles~\cite{zhang2013}, inertia has been estimated from the swing equation~\cite{mhawesh2025,mhawesh2026}, and phasor measurement unit (PMU) data have been used to validate steady-state models~\cite{saadeh2023} and to monitor dynamic line ratings~\cite{canas2025}.

\subsection{Metrics for Inverter-Based Resources}
The margin index also applies to IBRs, whose phase-locked loop (PLL) obeys an equation analogous to the swing equation~\cite{epri2018}. \emph{Grid strength}, measured by the short circuit ratio (SCR) and its multi-plant variants, affects how IBRs ride through disturbances~\cite{pes_tr68}; an SCR of 3 to 5 is commonly called weak and below 3 very weak~\cite{cigre671}. Low strength is linked to control oscillations, tripping, and poor power quality~\cite{nerc_weak}, and it has been studied for the Southwest Power Pool footprint~\cite{bowman2019}. The \emph{non-synchronous penetration ratio} bounds instantaneous wind and PV output on an island system~\cite{osullivan2014}. Added converter-based generation can both improve and degrade modal damping~\cite{gautam2009}, and the ride-through of grid-forming (GFM) inverters depends on delays in their control hierarchy~\cite{hepburn2024}.

\subsection{Measurement-Based Indicators and Contribution}
Statistics of ambient fluctuations offer a model-free view. Voltage variance near loads and line-current variance rise as a bifurcation nears~\cite{ghanavati2016}, and voltage variance has been used to trigger reactive support~\cite{chevalier2019}. The power flow Jacobian, whose singularity is tied to steady-state stability~\cite{sauer1990}, has been estimated from PMU data by total least squares~\cite{chen2016}, and the dynamic state Jacobian from ambient covariances~\cite{wang2018}. No single indicator, however, gives operators a clear warning for both static and dynamic limits.

This paper provides three contributions:
\begin{itemize}
\item States the relation between the load-flow Jacobian and the covariance matrices of PMU data, and uses it to estimate the Jacobian from \emph{time-lagged} covariances, which PMU noise does not bias.
\item Defines a \emph{covariance volatility indicator} (CVI) that is referenced to a secure baseline and corrected for the loads' own randomness.
\item Test results for synthetic PMU data from a four-bus system with a synchronous generator (SG) and an IBR that is either grid-following (GFL) or GFM. One indicator tracks the static limit, the other the dynamic limit.
\end{itemize}

\section{System Model}
\begin{figure}[t]
\centering\includegraphics[width=\columnwidth]{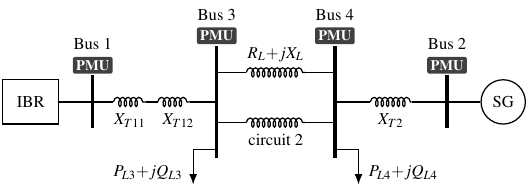}
\caption{Four-bus test system. PMUs report bus voltages at all buses and net injected currents at buses 1, 3, and 4.}
\label{fig:system}
\end{figure}

Fig.~\ref{fig:system} shows the test system: a PV plant at bus~1, an SG at bus~2, and loads at buses~3 and~4 joined by a double-circuit line. All quantities are in per unit on \SI{100}{\MVA}.

\subsection{Grid-Following IBR}
\begin{figure}[t]
\centering\includegraphics[width=\columnwidth]{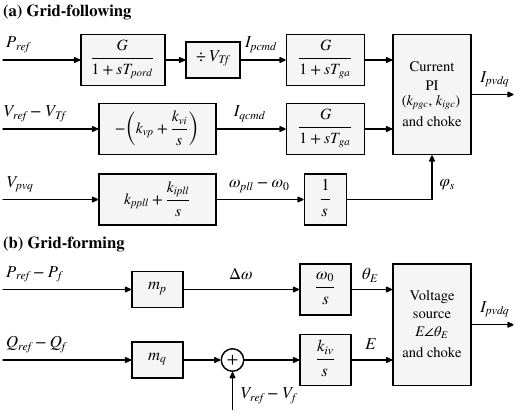}
\caption{IBR controls: (a) grid-following; (b) grid-forming with power--frequency and reactive power--voltage droop. $V_{Tf}$, $P_f$, $Q_f$, and $V_f$ are filtered measurements.}
\label{fig:controls}
\end{figure}

The GFL plant follows the WECC generic PV models~\cite{wecc2014}. Its state equations use the integral-state method of~\cite{kroutikova2007}. With the controls of Fig.~\ref{fig:controls}(a),
\begin{align}
T_{rv}\dot V_{Tf}&=V_T-V_{Tf}, \qquad T\,\dot V_T=G|V_1|-V_T,\nonumber\\
\dot\gamma&=V_{ref}-V_{Tf}, \qquad\;\; T_{pord}\dot P_{refd}=G P_{ref}-P_{refd},\nonumber\\
T_{ga}\dot I_{pord}&=G P_{refd}/V_{Tf}-I_{pord},\label{eq:gfl}\\
T_{ga}\dot I_{qord}&=-G\left[k_{vp}(V_{ref}-V_{Tf})+k_{vi}\gamma\right]-I_{qord},\nonumber\\
\dot\psi_p&=I_{pord}-I_{pvd}, \qquad \dot\psi_q=I_{qord}-I_{pvq},\nonumber\\
\dot\lambda&=V_{pvq}, \qquad \dot\varphi_s=k_{ppll}V_{pvq}+k_{ipll}\lambda+\omega_0 .\nonumber
\end{align}
The current controller sets the converter voltage to
\begin{equation}
\begin{aligned}
V_{sd}={}&k_{pgc}(I_{pord}-I_{pvd})+k_{igc}\psi_p\\
&+V_{pvd}+R_{ch}I_{pvd}-\omega L_{ch}I_{pvq}\\
V_{sq}={}&k_{pgc}(I_{qord}-I_{pvq})+k_{igc}\psi_q\\
&+V_{pvq}+R_{ch}I_{pvq}+\omega L_{ch}I_{pvd}
\end{aligned}
\label{eq:cc}
\end{equation}
and the choke currents obey
\begin{equation}
\begin{aligned}
(L_{ch}/\omega_0)\,\dot I_{pvd}&=V_{sd}-V_{pvd}-R_{ch}I_{pvd}+\omega L_{ch}I_{pvq}\\
(L_{ch}/\omega_0)\,\dot I_{pvq}&=V_{sq}-V_{pvq}-R_{ch}I_{pvq}-\omega L_{ch}I_{pvd}.
\end{aligned}
\label{eq:choke}
\end{equation}
Equations \eqref{eq:gfl} and \eqref{eq:choke} give twelve states. The converter is assumed to produce the ordered voltage exactly, and the feed-forward terms in \eqref{eq:cc} then cancel the choke coupling in \eqref{eq:choke}.

\subsection{Grid-Forming IBR}
The GFM option is the droop-controlled model REGFM\_A1~\cite{pnnl35110}, shown in Fig.~\ref{fig:controls}(b). An internal voltage $E\angle\theta_E$ behind the same choke obeys
\begin{equation}
\begin{aligned}
\dot\theta_E&=\omega_0 m_p(P_{ref}-P_f)\\
\dot E&=k_{iv}\left[V_{ref}-V_f+m_q(Q_{ref}-Q_f)\right]
\end{aligned}
\label{eq:gfm}
\end{equation}
where $\theta_E$ is measured in the nominal synchronous frame. First-order filters on $P$, $Q$, and $|V_1|$ bring the count to five states. Current limits are not modeled for either inverter.

\subsection{Synchronous Generator, Loads, and Network}
The SG is the two-axis model with an IEEE Type~1 exciter of~\cite{sauer2018}, with states $\omega$, $E'_q$, $E'_d$, $E_{fd}$, $V_R$, and $R_f$. The rotor angle $\delta$ is the angle reference, which removes the zero eigenvalue. A governor with \SI{5}{\percent} droop and a \SI{0.5}{s} lag is included because frequency would otherwise drift under random load. Loads follow the exponential model of~\cite{mondal2014},
\begin{equation}
P_{Li}=P_{Li0}\Bigl(\frac{V_i}{V_{i0}}\Bigr)^{n_p},\quad
Q_{Li}=Q_{Li0}\Bigl(\frac{V_i}{V_{i0}}\Bigr)^{n_q},\quad i=3,4
\label{eq:load}
\end{equation}
with $n_p=1$ (constant current) and $n_q=2$ (constant admittance). The network is algebraic, $\mathbf I=\mathbf Y\mathbf V$. Eliminating the algebraic variables and linearizing gives
\begin{equation}
\Delta\dot{\mathbf x}=\mathbf A\Delta\mathbf x+\mathbf B\Delta\mathbf u,\qquad
\Delta\mathbf y=\mathbf C\Delta\mathbf x+\mathbf D\Delta\mathbf u
\label{eq:lin}
\end{equation}
where $\mathbf u$ holds the PV power order and the four load powers and $\mathbf y$ the PMU quantities. The system has 19 states with GFL and 12 with GFM control. Parameters are listed in Table~\ref{tab:par}.

\begin{table}[t]
\caption{Model Parameters (pu on \SI{100}{\MVA}, Time in s)}
\label{tab:par}
\centering\footnotesize\setlength{\tabcolsep}{3pt}
\begin{tabular}{@{}l>{\raggedright\arraybackslash}p{0.84\columnwidth}@{}}
\toprule
Network & $X_{T11}=0.0332$ ($R=0.002$), $X_{T12}=0.033$, $X_{T2}=0.0625$; each 3--4 circuit $R_L=0.0085$, $X_L=0.072$, $B_L=0.0745$\\
SG      & $R_s=10^{-4}$, $X_d=1.8104$, $X_q=1.76$, $X'_d=0.2449$, $X'_q=1.0$, $T'_{do}=6.0$, $T'_{qo}=1.5$, $H=6.4$, $D=0.2$\\
Exciter & $K_A=20$, $T_A=0.2$, $K_E=0.5$, $T_E=0.314$, $K_F=0.063$, $T_F=0.35$\\
GFL     & $k_{vp}=0$, $k_{vi}=120$, $k_{pgc}=0.238$, $k_{igc}=73.08$, $k_{ppll}=60$, $k_{ipll}=1400$, $T_{rv}=T_{ga}=0.001$, $T_{pord}=0.02$, $T=0.01$, $G=1$\\
GFM$^{\mathrm{a}}$ & $m_p=0.05$, $m_q=0.05$, $k_{iv}=5.86$, filter time constants $0.02$\\
Choke   & $R_{ch}=0.0015$, $L_{ch}=0.15$\\
\bottomrule
\multicolumn{2}{@{}l}{$^{\mathrm{a}}$Droops on a \SI{200}{\MVA} base; all values within the ranges in~\cite{pnnl35110}.}
\end{tabular}
\end{table}

\section{Indicators from PMU Covariances}
\subsection{Jacobian and Covariance}
Let $\mathbf z=[\theta_1,\theta_3,\theta_4,V_3,V_4]\T$, with angles relative to bus~2, and let $\mathbf s=[P_1,P_3,P_4,Q_3,Q_4]\T$ be the matching injections. For small changes at fixed generator voltages,
\begin{equation}
\Delta\mathbf s=\J\,\Delta\mathbf z,\qquad
\J=\begin{bmatrix}\partial\mathbf P/\partial\boldsymbol\theta&\partial\mathbf P/\partial\mathbf V\\ \partial\mathbf Q/\partial\boldsymbol\theta&\partial\mathbf Q/\partial\mathbf V\end{bmatrix}.
\label{eq:J}
\end{equation}
The covariance of a random vector, $\Sig_{ab}=E\{(\mathbf a-\mathbf m_a)(\mathbf b-\mathbf m_b)\T\}$~\cite{devore1993,siouris1996}, passes through \eqref{eq:J} as
\begin{equation}
\Sig_{ss}=\J\Sig_{zz}\J\T,\qquad \Sig_{zz}=\J^{-1}\Sig_{ss}\J^{-\mathsf T},\qquad \J=\Sig_{sz}\Sig_{zz}^{-1}.
\label{eq:cov}
\end{equation}
The Jacobian is therefore not itself a covariance matrix: it is neither symmetric nor positive semidefinite. It is the map that links two of them, and this has two uses. The last relation in \eqref{eq:cov} gives $\J$ from measured data. The second shows why volatility warns of instability, since
\begin{equation}
\lambda_{\max}(\Sig_{zz})\ \ge\ \lambda_{\min}(\Sig_{ss})/\smin^2(\J)
\label{eq:bound}
\end{equation}
and so the voltage and angle covariance grows without bound as $\J$ approaches singularity.

Equation \eqref{eq:cov} is quasi-static. With dynamics, the covariance follows from the Lyapunov equation of \eqref{eq:lin},
\begin{equation}
\mathbf A_a\mathbf P+\mathbf P\mathbf A_a\T+\mathbf Q_a=\mathbf 0,\qquad \Sig_{yy}=\mathbf C_a\mathbf P\mathbf C_a\T
\label{eq:lyap}
\end{equation}
where subscript $a$ denotes augmentation with the noise states. $\mathbf P$ also diverges when any eigenvalue of $\mathbf A$ reaches the imaginary axis. The measured covariance thus responds to dynamic limits that $\J$ alone cannot show.

\subsection{Jacobian Estimation}
PMU errors bias the direct use of \eqref{eq:cov}. If the measured vector is $\mathbf z+\mathbf e$, then $\Sig_{zz}$ is replaced by $\Sig_{zz}+\mathbf R_e$ and the estimate shrinks toward zero. Errors that are independent between frames vanish, however, from covariances taken between \emph{different} times. The physical fluctuations do not, because load and machine dynamics correlate them over seconds. Lagged measurements can thus serve as instruments.

The estimate is further improved by fitting the sparse current balance instead of $\J$ entry by entry. For each bus $i\in\{1,3,4\}$ with neighbors $\mathcal N_i$,
\begin{equation}
I_i=\sum_{j\in\mathcal N_i}(-Y_{ij})(V_i-V_j)+Y_i^{sh}V_i=\mathbf h_i\T\mathbf c_i
\label{eq:row}
\end{equation}
where $\mathbf h_i$ collects the measured voltage phasors and $\mathbf c_i$ the unknown admittances. Only adjacency is assumed, not line data. With frames averaged in blocks of ten ($1/3$~s) and the instrument vector $\mathbf w_k=[\mathbf h_{k-2},\mathbf h_{k-1},\mathbf h_{k+1},\mathbf h_{k+2}]$, two-stage least squares gives
\begin{equation}
\hat{\mathbf c}_i=\left(\hat{\mathbf H}^{\mathsf H}\mathbf H\right)^{-1}\hat{\mathbf H}^{\mathsf H}\mathbf i_i,\qquad
\hat{\mathbf H}=\mathbf W(\mathbf W^{\mathsf H}\mathbf W)^{-1}\mathbf W^{\mathsf H}\mathbf H .
\label{eq:iv}
\end{equation}
$\hat\J$ is then evaluated from $\hat{\mathbf Y}$ at the window-mean voltages, and $\smin(\hat\J)$ is the \emph{static} indicator.

\subsection{Covariance Volatility Indicator}
Let $\Sig$ be the covariance of $[\theta_3,\theta_4,V_3,V_4]\T$ over a sliding window after linear detrending, and $\Sig_0$ its value in a secure baseline period. The indicator is
\begin{equation}
\CVI=\frac{1}{\rho}\sqrt{\lambda_{\max}\!\left(\Sig_0^{-1}\Sig\right)},\qquad
\rho^2=\frac14\sum_{m=1}^{4}\frac{\operatorname{var}(\xi_m)}{\operatorname{var}_0(\xi_m)} .
\label{eq:cvi}
\end{equation}
The eigenvalue is the largest growth in variance along any combination of load-bus angles and voltages, and it equals one at the baseline. The divisor $\rho$ is the growth of the loads' own randomness. It uses the measured load power less its voltage response from \eqref{eq:load},
\begin{equation}
\xi_{P_i}=\Delta P_{Li}-n_p\frac{\bar P_{Li}}{\bar V_i}\Delta V_i,\qquad
\xi_{Q_i}=\Delta Q_{Li}-n_q\frac{\bar Q_{Li}}{\bar V_i}\Delta V_i .
\label{eq:xi}
\end{equation}
The voltage correction is noteworthy. Near instability the voltage swings drive the load power, and dividing by the raw load-power variance would cancel the very growth that the indicator seeks.

\section{Simulation Setup}
\subsection{Operating Points in MATPOWER}
Power flows, the reference Jacobian, and the continuation power flow were computed with MATPOWER~8.1~\cite{matpower2011} under GNU Octave; the scripts use MATLAB-compatible syntax. The loads were not recorded with the original PSS/E solution. They were recovered here from its bus voltages and the branch data as $178.9+j50.8$ and $178.4+j62.9$~MVA at buses~3 and~4. Table~\ref{tab:pf} compares the solutions. All quantities agree closely except the bus~1 reactive power, for which \SI{76.9}{\Mvar} cannot be reconciled with the stated voltages and reactances. The Python model reproduces the MATPOWER Jacobian to within $6\times10^{-6}$~pu in every entry over 50 operating points.

\begin{table}[t]
\caption{Base-Case Power Flow}
\label{tab:pf}
\centering\footnotesize\setlength{\tabcolsep}{2.4pt}
\begin{tabular}{@{}lccccccc@{}}
\toprule
 & $V_3$ & $V_4$ & $\theta_1$ & $\theta_3$ & $\theta_4$ & $P_{G2}$ & $Q_{G1}$/$Q_{G2}$\\
 & (pu) & (pu) & (deg) & (deg) & (deg) & (MW) & (Mvar)\\
\midrule
PSS/E     & 0.9813 & 0.9820 & $-0.60$ & $-6.95$ & $-6.73$ & 188.7 & 76.9/81.7\\
MATPOWER  & 0.9813 & 0.9820 & $-0.70$ & $-7.01$ & $-6.77$ & 189.8 & 63.7/81.7\\
\bottomrule
\end{tabular}
\end{table}

\subsection{Synthetic PMU Data}
The nonlinear model is integrated in Python with a fourth-order Runge--Kutta step of $1/3$~ms. Each load $P$ and $Q$ carries an independent Ornstein--Uhlenbeck fluctuation of \SI{1}{\percent} of its mean with a \SI{1}{s} correlation time, and PV power one of \SI{0.5}{\percent} with \SI{5}{s}. Phasors are averaged over each frame and reported at \SI{30}{frames/s}. Independent complex Gaussian errors of \SI{0.05}{\percent} rms are added to every voltage and current phasor, well inside the \SI{1}{\percent} total vector error allowed by the synchrophasor standard~\cite{c37118}.

Stress is applied by scaling both loads by $\lambda$ while PV output stays fixed, so the SG supplies the growth. Slow secondary control is assumed to hold the scheduled generator voltages and frequency. Indicators use \SI{60}{s} windows. The baseline is \SI{20}{min} at $\lambda=1$. Alarm thresholds are the 99th percentile of CVI and the 1st percentile of $\smin(\hat\J)$ over 300 other windows at $\lambda=1$, and at most 1 of 100 further windows exceeded either one.

\section{Results}
\subsection{Stability Limits}
\begin{figure}[t]
\centering\includegraphics[width=\columnwidth]{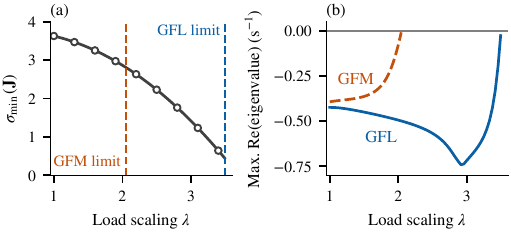}
\caption{Model results with both circuits in service. (a) Smallest singular value of the load-flow Jacobian from the Python model (line) and MATPOWER (markers), with the small-signal limits. (b) Largest real part of the system eigenvalues.}
\label{fig:limits}
\end{figure}

Fig.~\ref{fig:limits} and Table~\ref{tab:ramp} give the limits of the linearized model. With GFL control the system stays damped until $\lambda^\star=3.50$, where $\smin(\J)$ has dropped from 3.63 to 0.44. With GFM control a pair of eigenvalues crosses the axis at $\lambda^\star=2.05$ and \SI{0.26}{Hz}, while $\smin(\J)$ is still 2.81. Participation factors tie this mode to the SG field flux, exciter stabilizing loop, and rotor speed, with a smaller part from the inverter voltage loop. The static margin thus says little about the GFM limit. With one circuit out the limits fall to 3.05 and 1.88. As a check, $\smin(\J)$ is zero to five decimals at the nose of the MATPOWER continuation power flow, which occurs at $\lambda=2.59$ with constant-power loads. The voltage-dependent loads of \eqref{eq:load} draw less power as voltage falls and move this static limit outward.

The lower GFM limit is a property of this system and these gains and should not be generalized. The SG here is heavily loaded for its parameters, and no stabilizer is fitted.

\subsection{Jacobian Estimation}
\begin{figure}[t]
\centering\includegraphics[width=\columnwidth]{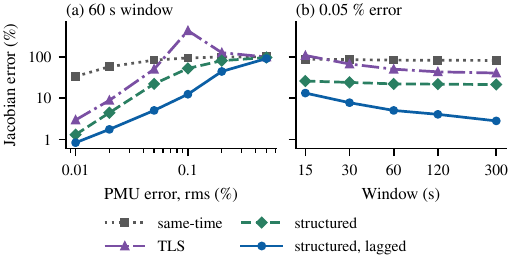}
\caption{Median relative error (Frobenius norm) of the estimated Jacobian at $\lambda=1$ with GFL control: (a) against PMU error; (b) against window length.}
\label{fig:jac}
\end{figure}

Fig.~\ref{fig:jac} compares four estimators: same-time covariances as in \eqref{eq:cov}, total least squares (TLS)~\cite{chen2016}, the structured fit \eqref{eq:row} without lags, and the proposed structured, lagged fit \eqref{eq:iv}. At \SI{0.05}{\percent} PMU error and a \SI{60}{s} window their median errors are 83, 50, 22, and \SI{5}{\percent}. Longer windows barely help the first, which is biased. They bring the proposed estimate to \SI{2.8}{\percent} at \SI{300}{s}. Accuracy also improves with loading, to \SI{1.3}{\percent} at $\lambda=2.75$, because fluctuations grow. The method has a clear limit: the error is \SI{12}{\percent} at \SI{0.1}{\percent} PMU error and \SI{44}{\percent} at \SI{0.2}{\percent}. Errors of that size call for longer windows or better instrument transformers.

\subsection{Indicators Along the Loading Path}
\begin{figure}[t]
\centering\includegraphics[width=\columnwidth]{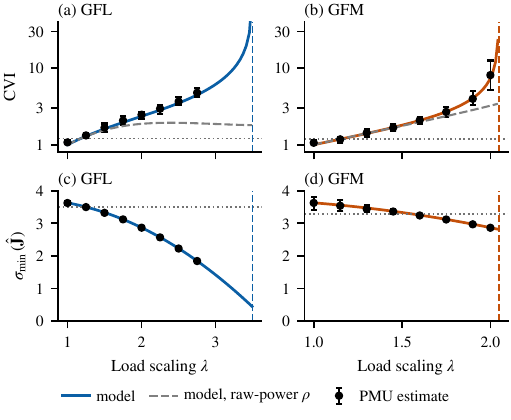}
\caption{Indicators against loading. Points: median and 5--95\% range of 60 windows (22 at $\lambda=2.0$ with GFM, where the run lost stability). Solid lines: model, from \eqref{eq:lyap} and $\smin(\J)$. Dashed vertical: small-signal limit. Dotted: alarm threshold.}
\label{fig:sweep}
\end{figure}

Fig.~\ref{fig:sweep} shows both indicators as loading rises. The PMU estimates follow the model predictions, which use no fitted quantity. CVI grows steeply toward the limit in both cases and reaches 8.1 at $\lambda=2.0$ with GFM control, \SI{2}{\percent} below the limit. The median $\smin(\hat\J)$ stays within \SI{1}{\percent} of its true value. It falls far with GFL control but only from 3.63 to 2.86 over the GFM range. If $\rho$ is computed from the raw load power, the indicator flattens or even declines near the limit (dashed gray), which confirms the need for the correction in \eqref{eq:xi}. Load exponents that are wrong by $\pm0.5$ in both $n_p$ and $n_q$ leave CVI rising but lower it by up to \SI{28}{\percent} for GFL and \SI{22}{\percent} for GFM control at the highest loading tested.

\subsection{Ramps to Instability}
\begin{table}[t]
\caption{Load Ramps to Instability (12 Runs Each) and False Alarms}
\label{tab:ramp}
\centering\footnotesize\setlength{\tabcolsep}{3pt}
\begin{tabular}{@{}lcc@{}}
\toprule
 & GFL & GFM\\
\midrule
Limit $\lambda^\star$, two circuits / one & 3.50 / 3.05 & 2.05 / 1.88\\
Loss of security in ramps, $\lambda$ & 3.01--3.15 & 2.01--2.07\\
\midrule
\multicolumn{3}{@{}l}{\emph{Median $\lambda$ at alarm (range); median lead time}}\\
CVI threshold & 1.25 (1.16--1.32) & 1.20 (1.11--1.26)\\
 & 21 min & 18 min\\
$\smin(\hat\J)$ threshold & 1.36 (1.25--1.42) & 1.59 (1.54--1.64)\\
 & 20 min & 10 min\\
CVI above 3 & 2.36 (2.16--2.50) & 1.85 (1.82--1.91)\\
 & 8.5 min & 4.2 min\\
\midrule
\multicolumn{3}{@{}l}{\emph{Secure 30-min runs with a false alarm, of 12}}\\
CVI / $\smin(\hat\J)$ / CVI above 3 & 5 / 1 / 0 & 1 / 2 / 0\\
\midrule
\multicolumn{3}{@{}l}{\emph{Secure windows flagged, of 60: loads twice as noisy}}\\
CVI / uncorrected CVI & 0 / 60 & 0 / 60\\
\multicolumn{3}{@{}l}{\emph{Secure windows flagged, of 60: PV four times as noisy}}\\
CVI / $\smin(\hat\J)$ & 59 / 0 & 60 / 0\\
\bottomrule
\end{tabular}
\end{table}

In a second test $\lambda$ rises linearly over \SI{30}{min}, to 3.6 with GFL and 2.4 with GFM control. Indicators are updated every \SI{5}{s}, and an alarm needs \SI{30}{s} of continuous exceedance. Security is declared lost when frequency deviates by \SI{3}{\percent} or $V_4$ falls below \SI{0.4}{\pu}. Table~\ref{tab:ramp} lists the outcome.

Every ramp is flagged by both indicators before security is lost. With GFM control CVI crosses its threshold 8~min before $\smin(\hat\J)$. The thresholds detect a \emph{departure from the baseline}, not imminent collapse, and alarms therefore come early. A fixed level such as $\CVI=3$, chosen here only as an illustration, sits closer to the limit and gave no false alarm in 24 secure runs. The GFL ramps end 10 to \SI{14}{\percent} below the small-signal limit because random load drives large excursions once damping and voltage support are low, so an eigenvalue margin alone is optimistic there. The lag-one autocorrelation of $V_4$, a common early-warning statistic, raised no alarm in any ramp, since the critical modes are oscillatory.

Two controls at $\lambda=1$ test false alarms. Doubling the load noise leaves CVI unchanged, whereas the uncorrected indicator ($\rho=1$) flags every window. Four times the PV variability does trigger CVI in nearly all windows, because $\rho$ covers only the loads. The Jacobian estimate is unaffected by either.

\subsection{Line Trip}
\begin{figure}[t]
\centering\includegraphics[width=\columnwidth]{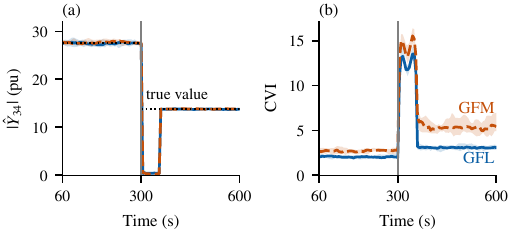}
\caption{Trip of one 3--4 circuit at 300~s with $\lambda=1.76$. (a) Estimated admittance between buses 3 and 4. (b) CVI. Solid: GFL; dashed: GFM (medians of 12 runs, 10--90\% bands).}
\label{fig:trip}
\end{figure}

Fig.~\ref{fig:trip} shows an unannounced trip of one circuit at $\lambda=1.76$. For the next \SI{60}{s} the window mixes two topologies: the estimate is not valid and the step inflates CVI, which serves as an event flag. Afterward $|\hat Y_{34}|$ settles at half its former value, within \SI{1}{\percent} of the true \SI{13.8}{\pu} in the median, with no topology input. CVI moves from 2.1 to 3.1 with GFL and from 2.7 to 5.3 with GFM control. The larger rise fits the GFM limit moving to $\lambda=1.88$, close to the operating point.

\section{Conclusions and Future Work}
This paper links the load-flow Jacobian to the covariance matrices of PMU data and derives two related indicators. The Jacobian maps one covariance to another, and time-lagged covariances recover it without bias from PMU noise. On a four-bus system with synthetic PMU data, the structured, lagged estimate reached a median error of \SI{5}{\percent} where total least squares results in \SI{50}{\percent}, and follows a line trip without topology data. Its smallest singular value tracked the approach to the static limit under GFL control. Under GFM control instability was oscillatory and arrived with \SI{78}{\percent} of the static margin intact, and the CVI gave an earlier and clearer warning.

These are initial results from a small system with full PMU coverage, a phasor network model, no inverter current limits, idealized Gaussian PMU errors, and assumed load exponents. The CVI also reacts to PV variability. Future work will:
\begin{itemize}
\item repeat the study in PSCAD with the detailed plant model, including faults, breaker clearing, and current limits;
\item extend $\rho$ to PV variability and estimate load exponents;
\item test larger networks with partial PMU coverage, several IBRs of both control types, and weak-grid conditions;
\item apply the method to recorded PMU data, with transformer bias, time-sync errors, and missing frames; and
\item combine the indicators with online inertia estimates~\cite{mhawesh2025} and dynamic line ratings~\cite{canas2025} in one security display.
\end{itemize}

\section*{Acknowledgment}
This manuscript was prepared with Dr.~Douglas A. Bowman as the lead author. Dr. Bowman passed away on May 14, 2025. The paper was completed with the help of Dr.~Mostafa Sedighizadeh, his friend and colleague at Southwest Power Pool. Claude (Anthropic) was used to edit the text, update the simulation and analysis code, and revise the figures. The second author reviewed the content and takes responsibility for it.

\bibliographystyle{IEEEtran}
\bibliography{references}
\end{document}